\pdfoutput=1
\documentclass{article}

\usepackage{arxiv}

\usepackage[utf8]{inputenc}
\usepackage[T1]{fontenc}

\usepackage{amsmath}
\usepackage{amssymb}
\usepackage{graphicx}
\usepackage{xcolor}
\usepackage{float}
\usepackage{placeins}
\usepackage{booktabs}
\usepackage{url}
\usepackage{microtype}
\usepackage{natbib}
\usepackage[colorlinks=true,breaklinks=true,pdftex]{hyperref}

\newenvironment{keyword}
  {\par\addvspace\medskipamount\rightskip=0pt plus1cm
   \def\sep{\ifhmode\unskip\nobreak\fi\ $\cdot$ }%
   \noindent\keywordname\enspace\ignorespaces}
  {\par}

\title{Shape-Morphing Mechanisms with Freeform Plates}

\author{%
  Siqi Li\textsuperscript{1} \quad
  Haoyu Tang\textsuperscript{1} \quad
  Kan Chen\textsuperscript{2} \quad
  Kenny Tsu Wei Choo\textsuperscript{1} \quad
  Peng Song\textsuperscript{1,}\thanks{Corresponding author.} \\
  \textsuperscript{1}Singapore University of Technology and Design, Singapore \\
  \textsuperscript{2}Singapore Institute of Technology, Singapore \\
}
\date{}

\hypersetup{
  pdftitle={Shape-Morphing Mechanisms with Freeform Plates},
  pdfauthor={Siqi Li, Haoyu Tang, Kan Chen, Kenny Tsu Wei Choo, Peng Song},
  pdfkeywords={Shape morphing, linkage mechanism, computational design, text prompt},
}

\begin{document}

\maketitle
\begin{figure}[H]
\centering
\vspace*{-6mm}
\includegraphics[width=\textwidth]{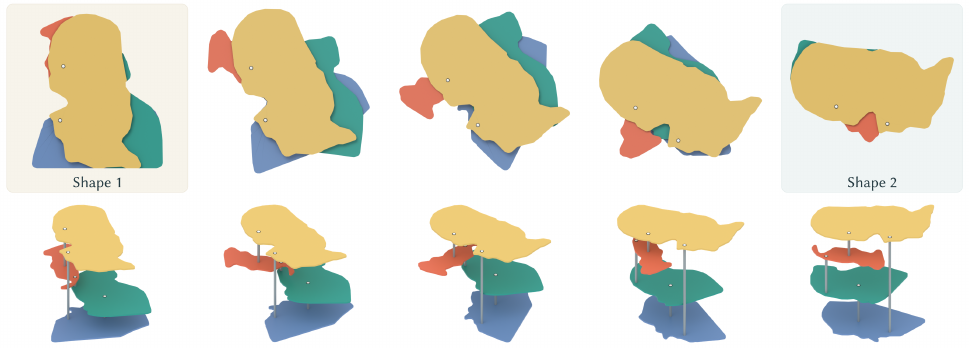}
\caption{
	We present the plate morpher, a new class of shape-morphing mechanisms that represent complex 2D shapes using the silhouette of stacked freeform plates.
	(Top) As a four-plate morpher is driven by a single actuator, its silhouette morphs from a human profile (Shape 1) to a map of the United States (Shape 2). 
	(Bottom) The corresponding exploded views visualize the four freeform plates as well as four pins (i.e., revolute joints) that connect the plates.
}
\label{fig:teaser}
\end{figure}


\begin{abstract}
Shape-morphing mechanisms composed of rigid links and revolute joints can approximate shape changes through relative motion of the links. 
Existing shape-morphing mechanisms generally model each link as a line segment, an arc, or a polygon. 
The relatively simple geometry of these links limits the range of shapes that such mechanisms can generate. 
To address this limitation, we propose modeling each link as a freeform plate and using the silhouette of stacked plates to represent complex 2D shapes. 
We call this new class of mechanisms {\em shape-morphing mechanisms with freeform plates}, or simply {\em plate morphers}. 
To generate complex 2D shapes using plate morphers, we first model their topology, geometry, and kinematics. 
We then present an optimization-based approach to designing plate morphers, assuming compatible target shapes are given. 
Lastly, we enable our approach to designing plate morphers from text prompt by generating compatible target shapes from text using a vision-language model.
We demonstrate the effectiveness of our technique by designing plate morphers that generate a variety of 2D shapes, validating their physical feasibility with 3D-printed prototypes, and presenting three applications of these mechanisms.

\end{abstract}

\begin{keyword}
	Shape morphing \sep 
	linkage mechanism  \sep 
	computational design \sep
	text prompt 
\end{keyword}


\section{Introduction}
\label{sec:intro}
Shape-morphing mechanisms are mechanisms that can morph between two or more shapes in a controlled manner. 
These mechanisms typically consist of rigid links and revolute joints, and approximate shape changes through relative motion of the links~\citep{Murray-2008-Shape-ChangingMechanisms}. 
Owing to their ability to achieve multiple functional configurations within a single mechanism, shape-morphing mechanisms have been used in many engineering applications, including 
morphing aircraft wings~\citep{Zhao-2012-MorphingAircraftWings},
morphing aircraft forebodies~\citep{Liu-2026-MorphingAircraftForebody}, 
shape-changing extrusion dies~\citep{Li-2015-PolymerExtrusionDies}, and
shape-morphing wheels of mobile robots~\citep{Ryu-2020-Shape-MorphingWheel}.

 {\em Shape generation} is the task of designing shape-morphing mechanisms to approximate two or more target shapes, with all rigid links of a mechanism jointly approximating each target shape in a specific configuration.
 Existing shape-morphing mechanisms~\citep{Murray-2008-Shape-ChangingMechanisms, Persinger-2009-ApproximatingShapeChanges, Funke-2017-PlanarMorphingMechanism} focus on generating relatively simple shapes, usually represented by 2D curves.
 This is because each link in these mechanisms is modeled as a line segment, an arc, or a polygon, allowing limited geometric variation.
 
 To generate complex shapes, we propose a new class of mechanisms called {\em shape-morphing mechanisms with freeform plates}, or simply {\em plate morphers}.  
A plate morpher is a generalized planar linkage mechanism with one degree of freedom (DOF).
 Our core idea is to model each link as a freeform plate rather than a line segment or an arc.
 By this, the  silhouette of stacked plates at a specific configuration can be used to approximate a complex 2D shape;  see Figure~\ref{fig:teaser} for an example. 
 Since the mechanism has only one DOF, it can be driven by a single motor or crank, simplifying the control required to generate each target shape.
 
In this paper, we aim to design plate morphers that generate 2D target shapes specified via a text prompt.
Our design problem is challenging due to three reasons.
First, freeform plates significantly enlarge the design space as we need to determine the geometry of each plate.
Second,  the plates have to satisfy several geometric constraints to represent the target shapes while remaining fabricable and functional. 
Third, we have to find compatible target shapes that can be represented by a single mechanism while matching the text prompt.
 
To address this challenge, we make the following technical contributions:
\begin{itemize}
	\item 
	We model the topology, geometry, and kinematics of plate morphers. 
	By simulating their motion over a complete cycle, we can identify the shapes they can generate.
	
	\item
	We present an optimization-based approach to designing plate morphers, assuming that compatible target shapes are given. 
	In particular, our approach automatically constructs the freeform geometry of the plates based on the target shapes and the mechanism's parameters.
	
	\item
	We enable our approach to designing plate morphers from text prompts by using a vision-language model (VLM) to generate compatible target shapes.
\end{itemize}

We show that plate morphers can have different topologies and numbers of plates, and can generate a variety of target shapes.
We validate the physical feasibility of these mechanisms by fabricating selected designs using 3D printing. 
 We demonstrate the usefulness of plate morphers through three applications.



\section{Related Works}

\paragraph{Mechanism design}
Two fundamental goals of mechanism design are: 
1) to guide an end-effector point along a prescribed trajectory (i.e., path generation); and
2) to guide a rigid body through a sequence of prescribed positions and orientations (i.e., motion generation).
A number of optimization-based and learning-based methods have been developed for path and motion generation using various types of mechanisms, including
planar linkages~\citep{Bacher-2015-LinkEdit, Nobari-2024-LInK, Ataei-2025-MechanismSynthesis, Bolanos-2026-MechaFormer},
3D cam-based mechanisms~\citep{Cheng-2021-3DCamFollower, Cheng-2022-3DCamLinkage}, and
multi-point conjugation mechanisms~\citep{Chen-2024-mpcMech, Chen-2026-mpcGear}.
Beyond generating a single path or motion, researchers have proposed computational methods for designing mechanical automata whose end-effectors generate multiple paths and/or motions, including
mechanical toys~\citep{Zhu-2012-MechanicalToy}, 
mechanical figures~\citep{Ceylan-2013-MechanicalAutomata}, 
mechanical characters~\citep{Coros-2013-MechanicalCharacters, Thomaszewski-2014-LinkageCharacters, Megaro-2014-ChaCra}, 
wind-up toys~\citep{Song-2017-Wind-upToy}, 
drawing machines~\citep{Roussel-2018-DrawingMachine}, 
walking automata~\citep{Bharaj-2015-WalkingAutomata}, and 
multi-pose mechanical objects~\citep{Nishida-2019-Multi-PoseLinkages}. 
Unlike the above works that focus on path and motion generation, we focus on shape generation, aiming to design a shape-morphing mechanism that generates two or more target shapes.

\paragraph{Shape-morphing mechanisms}
Existing works~\citep{Murray-2008-Shape-ChangingMechanisms} typically use a  two-phase procedure to design shape-morphing mechanisms for shape generation.
Given a set of target shapes represented by curves, they first determine the geometry of rigid links that approximate segments of these curves.
They then connect the links into a chain and add additional links to constrain its motion, typically reducing it to a single DOF.
This procedure was later extended to generate closed curves \citep{Persinger-2009-ApproximatingShapeChanges} and curves with significant differences in arc length \citep{Shamsudin-2013-DifferencesInArcLength}.
Other works improved shape-generation performance by 
designing multi-DOF mechanisms~\citep{Funke-2015-Multi-DOFMorphingMechanism}, 
synthesizing mechanism topology and dimensions simultaneously~\citep{Funke-2017-PlanarMorphingMechanism}, and 
combining multiple linkages following a tiling pattern to form a two-DOF mechanism array~\citep{Lusk-2027-Shape-MorphingMechanismArrays}. 
In all these works, each rigid link is modeled as a line segment, an arc, or a polygon, significantly limiting the complexity of the shapes that can be generated by these mechanisms. 

Our work differs from existing approaches in three respects.
First, we model each link as a freeform plate.
Second, we use the silhouette of stacked plates to represent complex 2D shapes. 
Third, our design approach allows users to easily specify desired shapes through text prompts.
Thanks to these changes, our approach allows generating complex 2D shapes that cannot be achieved by existing shape-morphing mechanisms.

\paragraph{Reconfigurable artifacts}
Reconfigurable artifacts utilize a common set of parts to achieve multiple forms, each with a different function and/or appearance~\citep{Garg-2016-Reconfigurables}. 
Computational approaches have been developed to design a wide range of such artifacts, including 
geometric dissections~\citep{Duncan-2017-Approximate-Dissections, Tang-2019-3DDissection, Qi-2026-VoronoiScissors}, 
reconfigurable furniture~\citep{Li-2015-FoldabilizingFurniture, Song-2017-ReconfigInterlock, Fu-2024-MagicFurniture}, 
reconfigurable garments~\citep{Lin-2025-Refashion, He-2026-ReconfigGarment}, 
transformable objects~\citep{Huang-2016-Transformable3DModels, Yuan-2018-Transformable}, 
bistable planar structures~\citep{Bharaj-2018-Metamorphs}, and 
foldable objects~\citep{Zhou-2014-Boxelization, Miyamoto-2017-Flat-FoldableModel, Yu-2019-LineUp}. 
Reconfigurable artifacts can transform between multiple forms usually through disassembly and reassembly or coordinated movement of multiple parts, which is a process that can be complex and require manual effort.
Similar to reconfigurable artifacts, our plate morphers also have multiple forms.
The advantage of plate morphers is that, as a one-DOF mechanism, it can transition between these forms easily through a single rotational input on the driving plate.
 

\begin{figure}[!b]
	\centering
	\includegraphics[width=\textwidth]{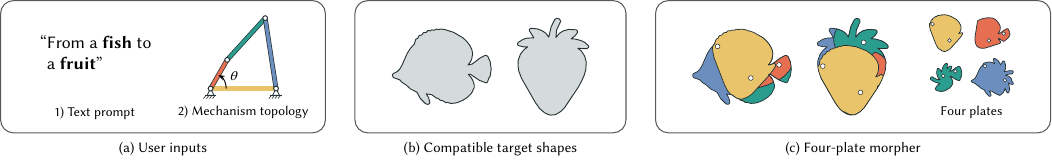}
	\vspace*{-2mm}
	\caption{
		Overview of our design problem. 
		(a) The design inputs include a text prompt specifying the desired 2D shapes and a selected mechanism topology.
		The design outputs include (b) compatible target shapes that match the text prompt and (c) a plate morpher that generates these compatible target shapes. 
		}
	\label{fig:overview}
\end{figure}

\section{Problem Definition and Overview}
\label{sec:problem-overview}

\paragraph{Problem definition} 
Our goal is to design a plate morpher for generating 2D target shapes.
To this end, the design input includes:
1) a text prompt to specify multiple (usually two) desired 2D target shapes; and
2) a selected topology of the plate morpher, including the number of plates and how these plates are connected;
see Figure~\ref{fig:overview}(a).  
Given these inputs, our approach aims to find compatible target shapes that match the text prompt and then to design a plate morpher that generates these target shapes;  see Figure~\ref{fig:overview}(b\&c).  
In particular, the designed plate morpher should satisfy the following requirements:
\begin{enumerate}
	\vspace*{1mm}
	\item 
	{\em Working mechanism.}  \
	The plate morpher should be a working mechanism, where the plates can move continuously  without collisions and singularities.
	
	\vspace*{1mm}
	\item 
	{\em Fabricable mechanism.} \
	The plate morpher should be fabricable. Therefore, each plate should be a single, fabricable piece of geometry without disconnected components or fragile features. 

	\vspace*{1mm}
	\item 
	{\em Shape generation.} \
	The silhouette of the plate morpher should approximate each target shape in a corresponding configuration of the mechanism.
\end{enumerate}

\paragraph{Overview of our approach} 
To address the design problem, we first model the topology, geometry, and kinematics of plate morphers in Section~\ref{sec:modeling}, allowing us to identify the shapes that a plate morpher can generate by simulating its motion over a complete cycle.
Sections~\ref{sec:design} and~\ref{sec:design-from-text} focus on designing  plate morphers for shape generation.
In Section~\ref{sec:design}, we assume that compatible target shapes are given, and propose a plate construction method that derives the plate geometry directly from the target shapes, mechanism, and their layout.
We then formulate plate morpher design as an optimization problem to automatically search for optimal mechanism and layout parameters for shape generation.
In Section~\ref{sec:design-from-text}, we extend the design approach to support target shapes specified via a text prompt by using a VLM to find compatible target shapes.


\begin{figure*}[!t]
	\centering
	\includegraphics[width=\textwidth]{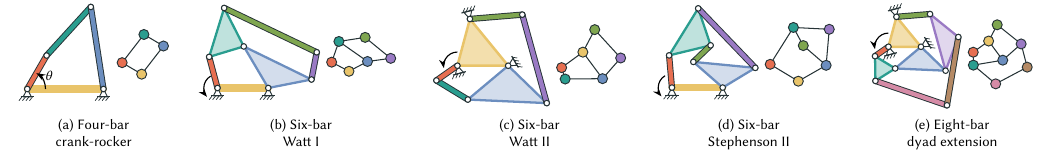}
	\caption{Example base mechanisms of plate morphers and corresponding graphs representing their topologies. 
		In a base mechanism, each bar represents a binary link connecting two joints, while a triangle represents a ternary link connecting three joints.
		In particular, 	the red link is the binary link that drives the mechanism, and $\theta$ denotes the driving angle.
		}
	\label{fig:topologies}
\end{figure*}

\section{Modeling Plate Morphers}
\label{sec:modeling}

In this section, we model plate morphers, including their topology, geometry, and kinematics.


\subsection{Topology Modeling}
\label{sec:model-linkage}
As mentioned in Section~\ref{sec:intro}, a plate morpher is a generalized planar linkage mechanism with one DOF.
The corresponding planar linkage of a plate morpher is called a base mechanism. 
A plate morpher and its base mechanism share the same topology. 
The topology $\mathcal{G}$ of a planar linkage mechanism specifies the links $L_1, \dots, L_{n_L}$, the joints $J_1, \dots, J_{n_J}$, and the pivots $\mathcal{K}_i$ of link $L_i$ that indicate the joints $J_k, k \in \mathcal{K}_i$ the link $L_i$ connects to. 
We represent the mechanism topology as a graph whose nodes are the links and whose edges are the joints following~\citet{FreudensteinDobrjanskyj1966TypeSynthesis}.
 
 To determine the topology of our one-DOF plate morpher, we refer to the Gr\"ubler--Kutzbach criterion~\citep{UickerEtAl2017TheoryOfMachines}: a planar linkage with only revolute joints and $n_L$ links has $M = 3(n_L - 1) - 2n_1$ degrees of freedom, where $n_1$ is the number of revolute joints. 
 In our case, we set $M = 1$ and we can calculate that the simplest topologies for our plate morpher are four-bar ($n_L = 4$, $n_1 = 4$), six-bar ($n_L = 6$, $n_1 = 7$), and eight-bar ($n_L = 8$, $n_1 = 10$).
Figure~\ref{fig:topologies} shows example base mechanisms and corresponding graphs representing their topologies.
In the rest of this paper, the link refers to the link of a plate morpher's base mechanism.

\begin{figure*}[t]
\centering
\includegraphics[width=\textwidth]{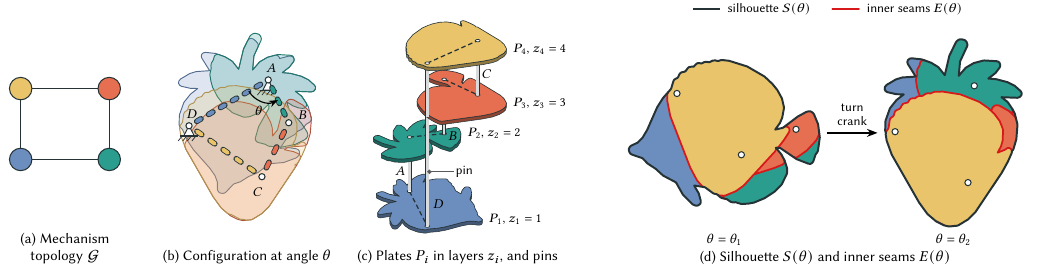}
\caption{
    Modeling of the plate morpher. 
    (a) The mechanism topology $\mathcal{G}$. 
    (b) The configuration of the mechanism at the driving angle $\theta$, with the links drawn as dashed lines and the corresponding plates shown in translucent. 
    (c) Exploded view of the plate morpher at $\theta$. The plates $P_i$ are shown in their layers $z_i$, numbered from bottom to top. 
    Each plate carries the pivots of its link (dashed line), and each pin is a shaft that connects two plates. 
    (d) The plate morpher with its driving angle turned from $\theta_1$ to $\theta_2$, where the silhouette $S(\theta)$ and the inner seams $E(\theta)$ are highlighted in black and red, respectively.
}
\label{fig:transformer_modeling}
\end{figure*}

\subsection{Geometry Modeling}
\label{sec:model-morpher}
We model the geometry of each link as  a freeform plate, and then stack all the plates in parallel layers along the joint rotation axes to avoid collision and hinge them together by pins. 

\paragraph{Plates} 
We model each link $L_i$ as a flat, rigid, and opaque freeform connected 2D region $P_i \subset \mathbb{R}^2$. 
The position $\bar{\mathbf{p}}_{ik}$ of the pivot $J_k$ ($k \in \mathcal{K}_i$) in the plate's local frame is determined by the link dimensions $\boldsymbol{\lambda}$ (Figure~\ref{fig:transformer_modeling}(b)), i.e., the lengths of the binary links and the shapes of the ternary links. 
In particular, the plate must hold all pivots of the link (Section~\ref{sec:model-linkage}) in one piece, each with a material margin $r_c$:
\begin{equation}
\bigcup_{k \in \mathcal{K}_i} \mathcal{B}(\bar{\mathbf{p}}_{ik}, r_c) \subseteq P_i,
\label{eq:plate}
\end{equation}
where $\mathcal{B}(\mathbf{x}, r)$ is the closed disk of radius $r$ centered at $\mathbf{x}$. These disks are the \emph{collars} of plate $P_i$, and their union is denoted by $\Omega_i = \bigcup_{k \in \mathcal{K}_i} \mathcal{B}(\bar{\mathbf{p}}_{ik}, r_c)$.

\paragraph{Layers and pins} The plates are stacked in the layer order $z = (z_1, \dots, z_{n_L})$, where each plate $P_i$ occupies a distinct layer $z_i \in \{1, \dots, n_L\}$, numbered from bottom to top (Figure~\ref{fig:transformer_modeling}(c)). 
A joint $J_k$ that connects links $L_i$ and $L_j$ is realized by a pin, modeled as a shaft that spans the layers from $z_i$ to $z_j$ and passes through every plate $P_l$ with $z_l$ where $z_i <z_l < z_j$.


\subsection{Kinematics Modeling}
\label{sec:model-kinematics}

We define the angle between the driving link (e.g., via a crank) and the fixed frame link as the driving angle $\theta$. 
Given the driving angle $\theta$, we solve the loop-closure equations $\boldsymbol{\Phi}(\mathbf{q}, \theta) = \mathbf{0}$ for the relative pose $\mathbf{q}$, which collects the angles of the other joints \citep{UickerEtAl2017TheoryOfMachines, Haug1989ComputerAided}. Composing these relative poses defines the global pose $g_i(\theta) \in \mathrm{SE}(2)$ of each link $L_i$ (and the plate $P_i$), which maps its local coordinates to world coordinates. A configuration is singular when $\det(\partial\boldsymbol{\Phi}/\partial\mathbf{q}) = 0$ \citep{GosselinAngeles1990Singularity}.

\paragraph{Pin sweeps} Since every plate has its own layer, the plates never collide with each other, but a pin can still collide with the plates it passes through. As the crank turns, the pin of joint $J_k$ between links $L_i$ and $L_j$ moves to the world position $\mathbf{p}_k(\theta) = g_i(\theta)(\bar{\mathbf{p}}_{ik})$. Over a full crank turn, it sweeps a stripe region $O_{kl}$ in every plate $P_l$ that it passes through
\begin{equation}
O_{kl} = \bigcup_{\theta \in [0, 2\pi)} \mathcal{B}\big(g_l(\theta)^{-1}(\mathbf{p}_k(\theta)),\, r_s\big),    
\label{eq:sweep}
\end{equation}
where $r_s$ is the shaft radius plus clearance. To avoid collisions, plate $P_l$ must leave this region empty, i.e., $P_l \cap O_{kl} = \emptyset$. 
\label{sec:model-silhouette} 

\paragraph{Silhouette} 
With the plates, their layers, and their motion defined, we now model the silhouette that the plate morpher generates. 
At the driving angle $\theta$, plate $P_i$ covers the region $g_i(\theta)(P_i)$ in world coordinates. We model the observation of the plate morpher as an orthographic view along the joint axes, with which the plate thickness and layer gaps do not affect the silhouette; see Figure~\ref{fig:transformer_modeling}(d) for an example.
With opaque plates, the silhouette of the plate morpher can be denoted as
\begin{equation}
S(\theta) = \bigcup_{i=1}^{n_L} g_i(\theta)(P_i).
\label{eq:silhouette}
\end{equation}

\paragraph{Inner seams} 
We always view the stack from the side of the top layer, so plates in higher layers occlude those in lower layers. Thus, the visible boundary of plate $P_i$ is
\begin{equation}
E_i(\theta) = g_i(\theta)(\partial P_i) \setminus \bigcup_{l \,:\, z_l > z_i} g_l(\theta)(P_l),
\end{equation}
where the unions run over all plates $P_l$ in front of plate $P_i$, and $\partial P_i$ denotes the boundary of $P_i$. Inside the silhouette, the viewer also sees seams formed by the irregular outlines of the plates. We denote these inner seams as
\begin{equation}
E(\theta) =  \left( \bigcup_i E_i(\theta) \right)  \setminus \partial S(\theta),
\end{equation}
where $\partial S(\theta)$ is the outline of the silhouette; see Figure~\ref{fig:transformer_modeling}(d) for an example. 
In practice, plate morphers should avoid messy inner seams to ensure a clean observation.


\begin{figure*}[!t]
	\centering
	\includegraphics[width=\textwidth]{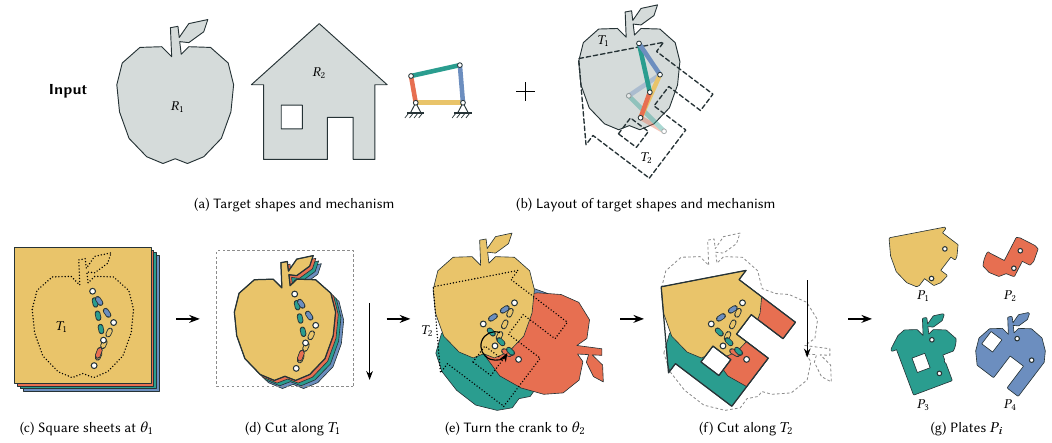}
	\caption{
		Forward design of plate morphers. 
		User inputs include (a) the target shapes $R_1$ and $R_2$ and the base mechanism parameters, together with (b) the layout parameters that place and align them, illustrated by the placement of the apple $T_1$ (gray) and the corresponding mechanism configuration at $\theta_1$, and by the placement of the house $T_2$ (dashed) and the mechanism configuration at $\theta_2$ (faded). 
		(c) At $\theta_1$, every plate is initialized as the same large square sheet that covers the apple $T_1$ (dotted). 
		(d) All plates are cut along $T_1$. 
		(e) The crank turns to $\theta_2$. The house $T_2$ (dotted) is shown at its target pose. 
		(f) All plates are cut along $T_2$. 
		(g) The constructed plates $\{ P_i \}$.
		}
	\label{fig:construction}
\end{figure*}

\section{Designing Plate Morphers from Compatible Target Shapes}
\label{sec:design}

To design plate morphers, we begin with a simplified version of the problem, assuming compatible target shapes are given. 
Section~\ref{sec:forward-design} first presents a forward design approach, allowing users to manually select base mechanism and layout parameters and then automatically construct plates' freeform geometries based on the  target shapes and these parameters.
However, manually selecting suitable design parameters requires trial and error, which can be tedious and time-consuming.
Therefore, Section~\ref{sec:inverse-design} presents an inverse design approach that formulates the search for optimal mechanism and layout parameters as an optimization problem and solves it using a numerical solver.


\subsection{Forward Design Approach}
\label{sec:forward-design}

The forward design approach takes the following user inputs:\
1) \(m\) 2D target shapes \(R_1, \dots, R_m\), where \(m\) is typically set to 2;\
2) a mechanism topology $\mathcal{G}$, specified by selecting a base mechanism type (see Figure~\ref{fig:topologies}).
In this approach, users manually adjust the design parameters through trial and error to achieve the target shapes.
To present the approach, we first introduce the design parameters and then a plate construction method that derives the freeform geometries of the plates directly from the target shapes and user-selected design parameters. 
Lastly, we discuss the limitations of this approach, motivating the inverse design approach presented in Section~\ref{sec:inverse-design}.

\paragraph{Design parameters}
The design parameters include
\begin{itemize}
\item 
{\em Mechanism parameters} \
that defines the geometry of the base mechanism, including the link dimensions $\boldsymbol{\lambda}$ and the layer order $z$ introduced in Section~\ref{sec:modeling}; see Figure~\ref{fig:construction}(a). 


\item 
{\em Layout parameters} \
that assign each target shape $R_j$ a \emph{target pose}, defined by a driving angle $\theta_j \in [0, 2\pi)$ and a transformation $\mathbf{M}_j$, such that $R_j$  with transformation $\mathbf{M}_j$ is approximated by the plate morpher’s silhouette $S(\theta_j)$ (i.e., $S(\theta_j)$ approximates $\mathbf{M}_j R_j$); see Figure~\ref{fig:construction}(b). 
\end{itemize}

Taking the four-bar topology as an example, we normalize the frame length to one, so the link dimensions $\boldsymbol{\lambda}$ are defined by the lengths of three links. 
Each target shape then adds five continuous parameters, namely its driving angle $\theta_j$, in-plane rotation, scale, and 2D position. 
A four-bar plate morpher thus has $3 + 5m$ continuous parameters, for example 13 for a pair of target shapes. It also has $m$ discrete parameters, namely the layer order which is one of the permutations, and $m - 1$ binary mirror flags that indicate whether each target shape except the first is mirrored. 

\begin{figure*}[!t]
	\centering
	\includegraphics[width=\textwidth]{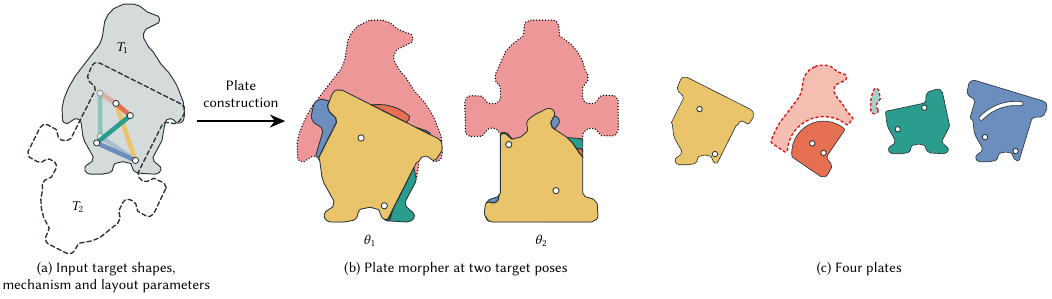}
	\caption{Forward design with a random candidate of the mechanism and layout parameters. (a)~Illustration of the input mechanism and layout parameters. (b)~At the two target poses $\theta_1$ and $\theta_2$, the plate morpher built by plate construction misses large regions of the target shapes (red). (c)~Its plates, whose disconnected components are outlined in red.}
	\label{fig:failure}
\end{figure*}

\paragraph{Plate construction} Instead of searching the geometry of the plates, we construct the plates directly from the design parameters by cutting material sheets along the target shapes, as illustrated in Figure~\ref{fig:construction}(c)--(g). We first turn the crank to the driving angle $\theta_1$, and place the first target shape in world coordinates as $T_1 = \mathbf{M}_1 R_1$. We then initialize every plate as the same large material sheet that covers $T_1$ and cut all plates along $T_1$, so that each plate becomes exactly shape $T_1$ in the local coordinates as
\begin{equation}
P_{i,1} = g_i(\theta_1)^{-1}(T_1).
\end{equation}
We repeat this cut for every remaining target shapes. For the $j$-th target shape, we turn the crank to $\theta_j$, place the shape as $T_j = \mathbf{M}_j R_j$, and cut all plates again along $T_j$, which gives
\begin{equation}
P_{i,j} = P_{i,j-1} \cap g_i(\theta_j)^{-1}(T_j), \quad j = 2, \dots, m.
\label{eq:cut}
\end{equation}
After the last cut, the plate $P_{i,m}$ holds exactly the material that approximates every target shape at its target pose.

We then complete each plate in three steps to obtain the final plates $P_i$.
First, we add the collars $\Omega_i$ to each plate, so that each plate holds all of its pivots as required by Eq.~\eqref{eq:plate}.
Then, we remove the sweeps $O_i = \bigcup_k O_{ki}$ of all pins that pass through the layer of $P_i$ to avoid collisions with pins. 
Finally, we remove the narrow parts that are not fabricable (narrower than $2r_o$) by a morphological opening, denoted $X \circ r_o$ for a region $X$. 
\begin{equation}
P_i = \big((P_{i,m} \cup \Omega_i) \setminus O_i\big) \circ r_o.
\label{eq:repair}
\end{equation}

The topology $\mathcal{G}$ and the link dimensions $\boldsymbol{\lambda}$ determine the global poses function $g_i(\theta)$ and the pivots $\bar{\mathbf{p}}_{ik}$, the layer order $z$ determines which pins pass through which plates and hence the sweeps $O_i$, and the target shapes $R_j$, placed at their target poses $(\theta_j, \mathbf{M}_j)$, determine where the plates are cut. We therefore define the plate geometry as a function of these variables,
\begin{equation}
(P_1, \dots, P_{n_L}) = \mathcal{C}\big(\mathcal{G}, \boldsymbol{\lambda}, z, \{(R_j, \theta_j, \mathbf{M}_j)\}_{j=1}^{m}\big),
\label{eq:construction}
\end{equation}
which applies Eqs.~\eqref{eq:cut} and~\eqref{eq:repair}.

\paragraph{Limitations}
Although this construction fits the plates directly to the target shapes and mechanism, it may also cause several failures and artifacts. First, the cuts only remove material, so target area that no cut plate reaches stays missing in the silhouette. Second, a cut plate may lose the material around its pivots, and the plate may even fall apart into several pieces, so that it no longer holds and connects its pivots as required by Eq.~\eqref{eq:plate}. Finally, the edges cut along one target shape that lie inside the other target shapes may create many distracting seams. Whether these failures occur depends on the input of the construction method, as illustrated in Figure~\ref{fig:failure}. 
In Section~\ref{sec:inverse-design}, we address these issues with an optimization that searches the two classes of parameters for inverse design of plate morphers.


\begin{figure*}[!t]
	\centering
	\includegraphics[width=\textwidth]{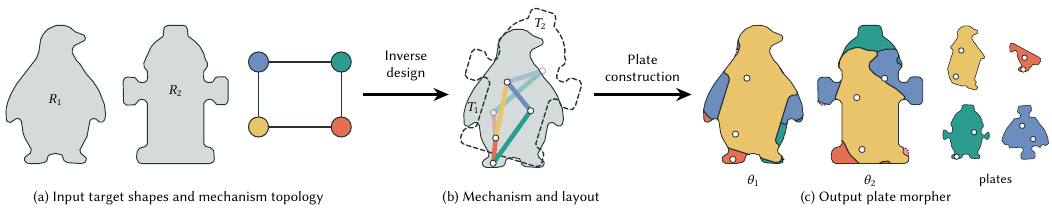}
	\caption{
		Inverse design for  plate morphers. 
		(a) The user input consists of the target shapes $R_1$ and $R_2$ and the mechanism topology $\mathcal{G}$. 
		Inverse design searches for the mechanism parameters and the layout parameters, which builds every candidate by plate construction and minimizes its objective. 
		(b) The output mechanism and layout. 
		(c) The plate morpher constructed from the computed mechanism and layout parameters, shown at $\theta_1$ and $\theta_2$, and its four plates.}
	\label{fig:parameters}
\end{figure*}

\subsection{Inverse Design}
\label{sec:inverse-design}

Given the target shapes and mechanism topology, inverse design aims to automatically search for the mechanism and layout parameters such that the resulting plate morpher satisfies the requirements in Section~\ref{sec:problem-overview}; see Figure~\ref{fig:parameters}.
In particular, we formulate this search as an optimization problem and describe its objective functions, constraints, and solver in turn.  


\paragraph{Objective functions} Following the requirements in Section~\ref{sec:problem-overview}, we evaluate a valid design by two objectives: silhouette fidelity and seam plausibility. Let $S_j = S(\theta_j)$ be the silhouette at the target pose of $R_j$, and $T_j = \mathbf{M}_j R_j$ the placed target shape. Since the constructed plates never cover the area outside a target shape, the silhouette can only miss parts of the target shape. We therefore measure silhouette fidelity by the missing area relative to the target area,
\begin{equation}
E_{\mathrm{sil}} = \frac{1}{m} \sum_{j=1}^{m} \frac{\lvert T_j \setminus S_j\rvert}{\lvert T_j\rvert}.
\label{eq:sil-loss}
\end{equation}
For seam plausibility, we penalize the inner seams $E(\theta_j)$ of Section~\ref{sec:model-silhouette}, which are visible inside the silhouette and distract the viewer, by their length relative to the target outline,
\begin{equation}
E_{\mathrm{seam}} = \frac{1}{m} \sum_{j=1}^{m} \frac{\ell\big(E(\theta_j)\big)}{\ell(\partial T_j)},
\label{eq:seam-loss}
\end{equation}
where $\ell(\cdot)$ denotes the length of a curve.

\paragraph{Constraints} A valid design of our plate morpher must satisfy the following six constraints. The first three ensure that the plate morpher is a working mechanism and the other three ensure that it is a fabricable mechanism, following the requirements in Section~\ref{sec:problem-overview}.
\begin{itemize}
\item \textbf{Full crank rotation.} The crank must rotate fully, so that the plate morpher passes through every target pose looply. That is, the loop-closure equations must have a solution at every driving angle,
\begin{equation}
\forall\, \theta \in [0, 2\pi),\ \exists\, \mathbf{q} \ \text{such that}\ \boldsymbol{\Phi}(\mathbf{q}, \theta) = \mathbf{0}.
\end{equation}

\item \textbf{Singularity-free motion.} The mechanism must avoid singular configurations during the motion. We measure the distance to singularity by the smallest singular value $\sigma_{\min}$ of the Jacobian $\partial\boldsymbol{\Phi}/\partial\mathbf{q}$ (Section~\ref{sec:model-kinematics}). To avoid singular configurations, we require
\begin{equation}
\min_{\theta \in [0, 2\pi)} \sigma_{\min}\Big(\frac{\partial\boldsymbol{\Phi}}{\partial\mathbf{q}}\big(\mathbf{q}(\theta), \theta\big)\Big) \geq \epsilon,
\label{eq:singularity}
\end{equation}
where $\mathbf{q}(\theta)$ is the solution of the loop-closure equations at the driving angle $\theta$. We set $\epsilon = 0.01$ in our experiments.

\item \textbf{Collision-free motion.} Every plate must avoid collisions with the pins that pass through its layer, as stated in Section~\ref{sec:model-kinematics} and Eq.~\eqref{eq:sweep}. The plates must satisfy the collision-free condition:
\begin{equation}
P_l \cap O_{kl} = \emptyset.
\end{equation}

\item \textbf{Pivot support.} Every plate must hold all of its pivots with a material margin $r_c$, that is, it must contain its collars, $\Omega_i \subseteq P_i$, as required by Eq.~\eqref{eq:plate}. 

\item \textbf{Connected geometry.} Every plate must be one rigid part, i.e., a single connected piece that joins all of its pivots. 

\item \textbf{Structural soundness.} No plate may contain fragile features, that is, every point of a plate must lie in a disk of radius $r_o$ inside the plate,
\begin{equation}
\forall\, \mathbf{x} \in P_i,\ \exists\, \mathbf{y} \ \text{such that}\ \mathbf{x} \in \mathcal{B}(\mathbf{y}, r_o) \subseteq P_i.
\end{equation}
\end{itemize}

\paragraph{Solver}
\label{sec:solver}
Given the target shapes and the mechanism topology $\mathcal{G}$, our solver searches the link dimensions $\boldsymbol{\lambda}$, the layer order $z$, and the target poses $(\theta_j, \mathbf{M}_j)$, and every evaluation builds the plates from them by Eq.~\eqref{eq:construction}. We combine the two objectives into a weighted energy
$E = E_{\mathrm{sil}} + w_{\mathrm{seam}}\,E_{\mathrm{seam}}$, where we set $w_{\mathrm{seam}} = 0.1$ in our implementation. We check the constraints for every candidate and add a constant penalty to the energy $E$ for each violation. Since $E$ is not differentiable, we minimize it with differential evolution (DE) \citep{StornPrice1997DifferentialEvolution}, a derivative-free global optimizer. Table~\ref{tab:optimization-results} reports the silhouette and seam errors and optimization times for the results shown in the paper.

\begin{figure*}[t]
	\centering
	\includegraphics[width=\textwidth]{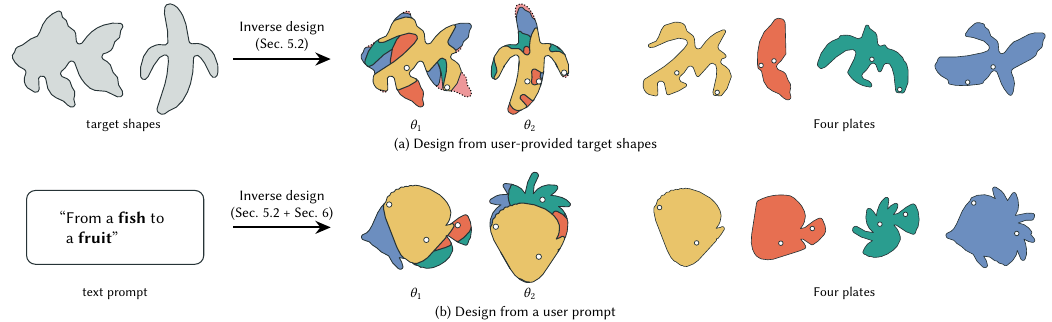}
	\caption{
	(a) Inverse design from incompatible target shapes may lead to undesirable results; e.g., the designed plate morpher fails to generate parts of the target shapes, such as the lower lobe of the goldfish's tail and the tip of the banana.
	(b) Inverse design from target shapes specified via a text prompt helps to alleviate the issue.
	}
	\label{fig:compatibility}
\end{figure*}

\section{Designing Plate Morphers from Text Prompts}
\label{sec:design-from-text}
In Section~\ref{sec:design}, we design a plate morpher from given target shapes, assuming that they are {\em compatible}, i.e., that they can be represented well by a single plate morpher. 
This assumption is necessary since our inverse design method does not work well for a set of arbitrarily selected target shapes. 
Incompatible target shapes lead to unacceptable results even after the optimization, such as large missing regions in the silhouettes or disconnected plates; see Figure~\ref{fig:compatibility} (top). 
Therefore, the target shapes must be chosen carefully.

To address this issue, we propose to generate compatible target shapes from user-specified text prompts, and use them for inverse design of plate morphers as presented in Section~\ref{sec:inverse-design}; see Figure~\ref{fig:compatibility} (bottom).  
The mapping from a text prompt to target shapes has a huge design space, and finding a set of compatible shapes in it requires reasoning about the structure and appearance of the prompted objects. Based on this observation, we generate the target shapes with a VLM agent, which is capable of such reasoning. 

We model the VLM agent as a function $\mathcal{A}$ that maps a user prompt $\mathbf{c}$ and a system prompt $p_{\mathrm{sys}}$ to the target shapes as $(R_1, \dots, R_m) = \mathcal{A}(\mathbf{c}; p_{\mathrm{sys}})$. The user prompt $\mathbf{c}$ names $m$ objects, and $R_j$ is the target shape of object $c_j$. In our pipeline, we design the system prompt once and share it among all inputs. 
We denote the inverse design method of Section~\ref{sec:design} as a function $\mathcal{D}$ that takes the target shapes and selected topology and returns the silhouettes $S_j = S(\theta_j)$ of the designed plate morpher at their target poses, as $(S_1, \dots, S_m) = \mathcal{D}(R_1, \dots, R_m)$. 
We measure the fidelity of these final silhouettes against the text prompt. 
Our goal is thus to design the system prompt that maximizes the expectation of fidelity after the optimization, over the text prompts that users may provide and over the randomness of the VLM agent. 
However, this expected fidelity has no closed form, since evaluating it requires running both the VLM agent and the optimization. 

In our experiments, we design the system prompt empirically. 
We first randomly generate a set of target shapes and run the optimization of Section~\ref{sec:design} to obtain the corresponding plate morphers. From enough pairs of target shapes and optimized plate morphers, we then analyze how the final fidelity depends on the target shapes. We observe that a set of target shapes must overlap well at every relative rotation to be compatible, so the target shapes must avoid long outlines, deep notches, bays, and thin-framed shapes. Based on this observation, we design the system prompt with the help of a large language model to guide the VLM agent toward compatible target shapes, by explicitly describing the most common failure cases and giving few-shot examples. Please refer to the supplementary material for our system prompt.


\begin{table}[!t]
\centering
\footnotesize
\setlength{\tabcolsep}{4.5pt}
\setlength{\belowcaptionskip}{2pt}
\renewcommand{\arraystretch}{0.9}
\caption{Statistics of the results shown in this paper. From left to right refers to the user prompt, the topology, values of two objective functions, and time taken to design each plate morpher.}
\label{tab:optimization-results}
\begin{tabular}{@{}lllrrc@{}}
\toprule
Fig & User prompt & Topology & $E_{\mathrm{seam}}$ & $E_{\mathrm{sil}}$ &
  \begin{tabular}[t]{@{}c@{}}
    Time \\[-2pt]
    \makebox[0pt][c]{\scriptsize (min)}
  \end{tabular} \\
\midrule
\ref{fig:teaser} & From a \textbf{human profile} to a \textbf{map of the United States} & Four-bar & 0.469 & 0.55\% & 31 \\
\ref{fig:overview} & From a \textbf{fish} to a \textbf{strawberry} & Four-bar & 0.552 & 0.48\% & 37 \\
\ref{fig:construction} & From an \textbf{apple} to a \textbf{house} & Four-bar & 0.401 & 0.57\% & 26 \\
\ref{fig:parameters}(c) & From a \textbf{penguin} to a \textbf{fire hydrant} & Four-bar & 0.473 & 0.46\% & 39 \\
\addlinespace[1.5pt]
\ref{fig:virtual_pairs} (top left) & From a \textbf{mushroom} to a \textbf{car} & Four-bar & 0.836 & 0.34\% & 32 \\
\ref{fig:virtual_pairs} (top right) & From a \textbf{map of Africa} to a \textbf{map of Australia} & Four-bar & 0.516 & 0.52\% & 31 \\
\ref{fig:virtual_pairs} (bottom left) & From the \textbf{Stanford bunny} to \textbf{Spot} & Four-bar & 0.543 & 0.75\% & 35 \\
\ref{fig:virtual_pairs} (bottom right) & From a \textbf{cat} to a \textbf{teapot} & Four-bar & 0.605 & 1.35\% & 36 \\
\addlinespace[1.5pt]
\ref{fig:virtual_motion} & From an \textbf{egg} to an \textbf{emerging chick} via a \textbf{chick peeking out} & Four-bar & 0.638 & 0.92\% & 45 \\
\ref{fig:virtual_topology} (4 plates) & From a \textbf{mushroom} to a \textbf{car} to a \textbf{boot} & Four-bar & 0.762 & 3.42\% & 36 \\
\ref{fig:virtual_topology} (6 plates) & From a \textbf{mushroom} to a \textbf{car} to a \textbf{boot} & Six-bar Watt II & 0.952 & 1.78\% & 52 \\
\ref{fig:virtual_topology} (8 plates) & From a \textbf{mushroom} to a \textbf{car} to a \textbf{boot} & Eight-bar & 1.189 & 1.00\% & 87 \\
\addlinespace[1.5pt]
\ref{fig:virtual_seeds} (Seed 1) & From a \textbf{fish} to a \textbf{bird} & Four-bar & 0.591 & 0.92\% & 34 \\
\ref{fig:virtual_seeds} (Seed 2) & From a \textbf{fish} to a \textbf{bird} & Four-bar & 0.512 & 0.33\% & 31 \\
\ref{fig:virtual_seeds} (Seed 3) & From a \textbf{fish} to a \textbf{bird} & Four-bar & 0.512 & 0.58\% & 37 \\
\ref{fig:virtual_seeds} (Seed 4) & From a \textbf{fish} to a \textbf{bird} & Four-bar & 0.605 & 0.89\% & 32 \\
\bottomrule
\end{tabular}
\end{table}

\begin{figure}[!t]
	\centering
	\includegraphics[width=0.92\linewidth]{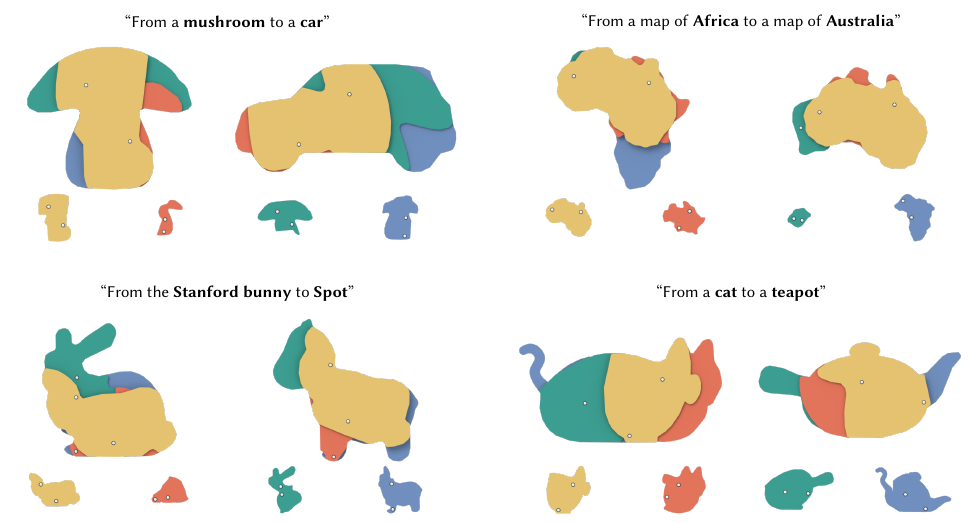}
	\caption{Four-bar plate morphers designed for the four text prompts shown above their target poses. The plates of each mechanism are shown below its two target poses.}
	\label{fig:virtual_pairs}
\end{figure}

\begin{figure}[!t]
	\centering
	\includegraphics[width=0.92\linewidth]{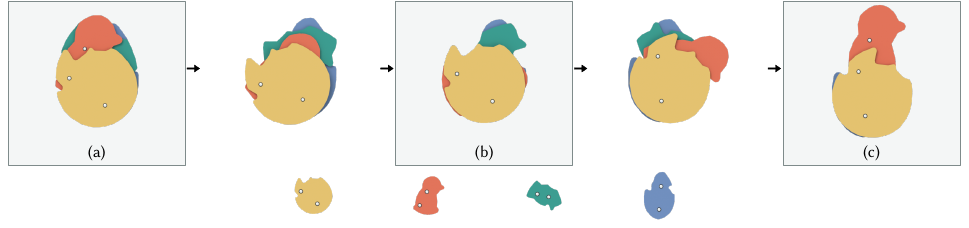}
	\caption{A plate morpher with three target shapes that animates a chick hatching from an egg. As the crank turns, its silhouette shows (a)~the egg, (b)~the chick peeking out, and (c)~the chick emerging, with one intermediate configuration between consecutive target poses (white boxes).}
	\label{fig:virtual_motion}
\end{figure}

\begin{figure}[!t]
	\centering
	\includegraphics[width=0.92\linewidth]{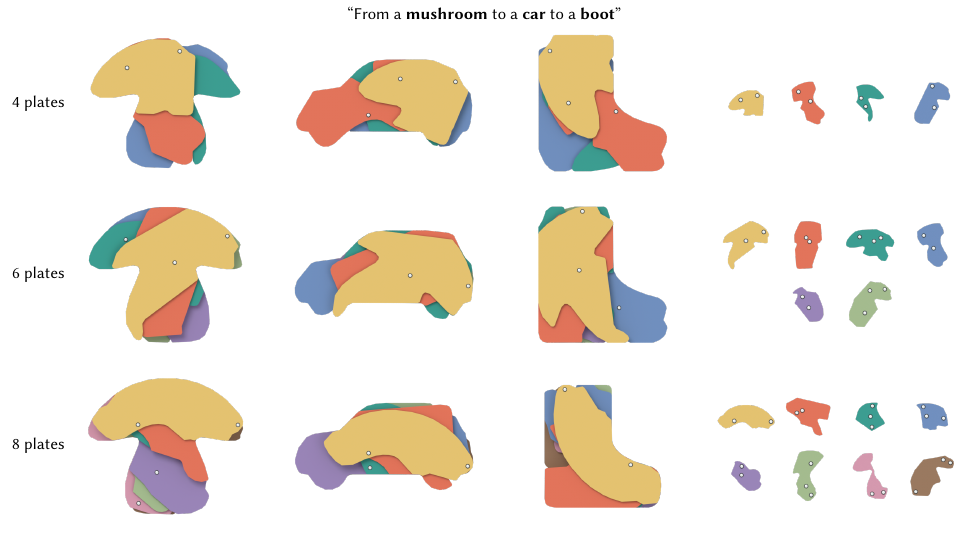}
	\caption{Plate morphers with four-, six-, and eight-bar topologies designed for the same three target shapes, a mushroom, a car, and a boot. Each row shows one design at its three target poses, and the rightmost column shows its plates. In this example, all three silhouettes become closer to their target shapes as the number of plates increases, with each design optimized with the same number of evaluations.}
	\label{fig:virtual_topology}
\end{figure}

\section{Results}

\renewcommand{\topfraction}{0.9}
\renewcommand{\bottomfraction}{0.5}
\renewcommand{\textfraction}{0.1}
\renewcommand{\floatpagefraction}{0.8}
\setcounter{topnumber}{3}
\setcounter{totalnumber}{4}
\setlength{\textfloatsep}{6pt plus 2pt minus 2pt}
\setlength{\floatsep}{4pt plus 2pt minus 1pt}
\setlength{\abovecaptionskip}{3pt}
\setlength{\belowcaptionskip}{0pt}

We implemented our approach in Python and ran all experiments on a Mac with a 12-core Apple M2 processor and 32~GB of RAM, using Shapely for the cutting and morphological opening operations. Table~\ref{tab:optimization-results} reports the statistics of all the results shown in this paper. We observe that more plates improve the fidelity at the cost of longer seams and longer optimization. For the mushroom, car, and boot (Figure~\ref{fig:virtual_topology}), going from the four-bar to the eight-bar topology lowers $E_{\mathrm{sil}}$ from 3.42\% to 1.00\%, while $E_{\mathrm{seam}}$ grows from 0.76 to 1.19 and the optimization time from 36 to 87 minutes.

\begin{figure}[t]
\centering
\includegraphics[width=0.69\linewidth]{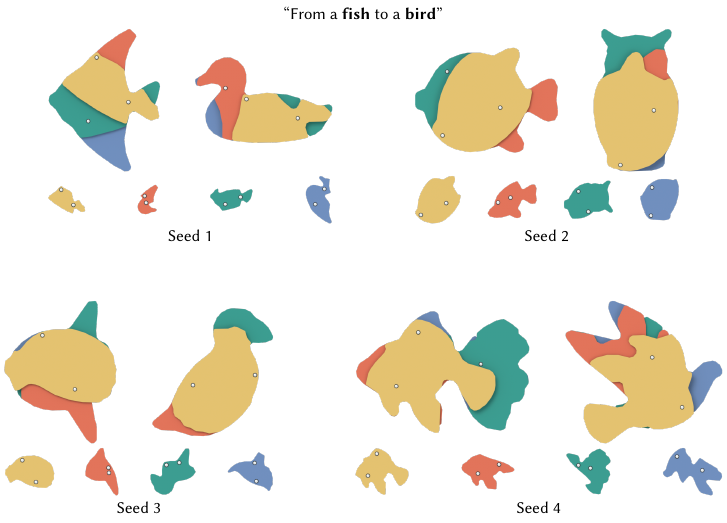}
\caption{Four plate morphers designed for the same fish-to-bird text prompt. Seed~1 through Seed~4 identify four VLM runs whose target shapes were selected for diversity. Each design is shown at its two target poses, with its four plates below.}
\label{fig:virtual_seeds}
\end{figure}

\paragraph{Virtual results}
Figures~\ref{fig:virtual_pairs}--\ref{fig:virtual_seeds} show a variety of plate morphers designed by our method. In particular, our method allows designing plate morphers from different text prompts with four plates (Figure~\ref{fig:virtual_pairs}). Our method can also design for more than two target shapes, such as the three target shapes showing the animation of a chick hatching from an egg (Figure~\ref{fig:virtual_motion}), and allows designing plate morphers with different topologies of four, six, and eight plates (Figure~\ref{fig:virtual_topology}). Different VLM runs for the same text prompt can also produce different plate morphers (Figure~\ref{fig:virtual_seeds}). For each of these results, our method computes the link dimensions, the layer order, the target poses, and the plate geometry of the plate morpher, so that its silhouette approximates every target shape at its target pose. Please refer to the accompanying video for the animations of these designs.

\begin{figure}[t]
\centering
\includegraphics[width=0.92\linewidth]{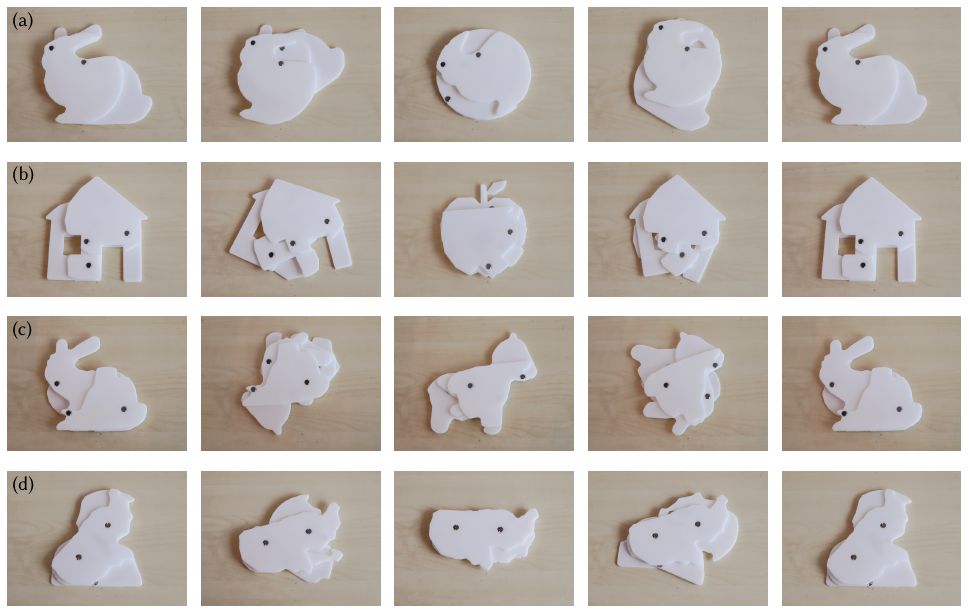}
\caption{Four fabricated plate morphers at five configurations over one crank turn. Each row shows the transition from the starting shape to the second target shape and back, from left to right. (a)~Bunny and circle. (b)~House and apple. (c)~Stanford bunny and Spot. (d)~Human profile and U.S. map.}
\label{fig:fabrication}
\end{figure}

\paragraph{Fabrication results}
To validate the functionality of plate morphers, we fabricate four designs. The prototypes reproduce a bunny and a circle, a house and an apple, the Stanford bunny and Spot (Figure~\ref{fig:virtual_pairs}), and a human profile and a map of the United States (Figure~\ref{fig:teaser}). We print the plates in UV-curable resin with a Lite SPSS600 printer and assemble them with Chicago screws as the pins. The screw heads sit in pockets in the plates, keeping the assembled mechanisms compact. The bunny--circle and house--apple prototypes are about 15~mm thick. Figure~\ref{fig:fabrication} shows the four plate morphers moving between their target shapes. The accompanying video shows each prototype in motion.

\begin{figure}[t]
\centering
\includegraphics[width=0.92\linewidth]{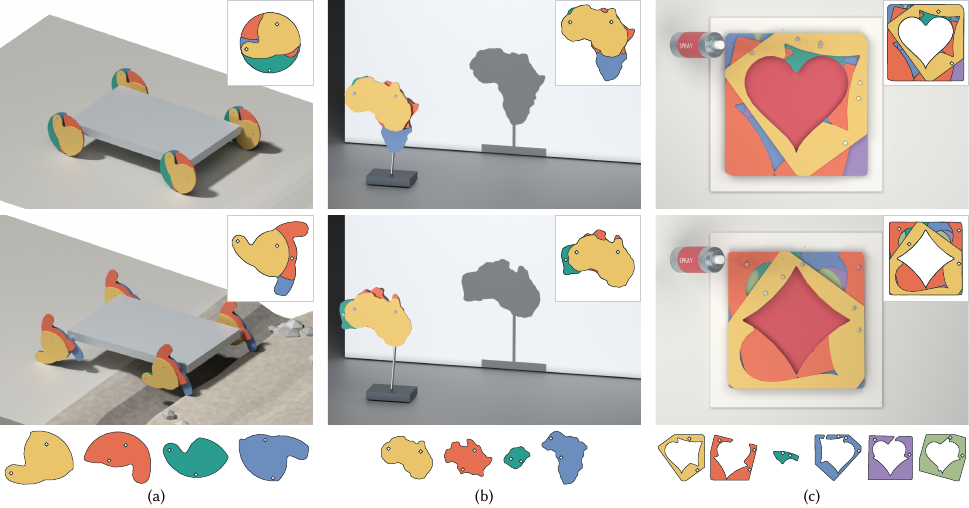}
\caption{Rendered applications of plate morphers, each at two target poses (top and bottom), with the corresponding plates below. (a)~Reconfigurable wheels that roll as round wheels on flat ground and expand into hooked shapes to traverse rugged terrain. (b)~A shadow art device that uses the Africa--Australia design from Figure~\ref{fig:virtual_pairs} to cast both outlines. (c)~A spray-paint stencil whose aperture changes from a heart to a star.}
\label{fig:applications}
\end{figure}

\paragraph{Applications} 
We demonstrate the usefulness of our plate morpher with three applications in Figure~\ref{fig:applications}, i.e. reconfigurable wheels, shadow art, and spray-paint stencil. Please refer to the accompanying video for the animations of these applications.
\begin{itemize}
\item \textbf{Reconfigurable wheels.} In this application, we design a plate morpher as a four-bar shape-morphing wheel, which allows mobile robots to roll fast on flat ground and to climb steps on rugged terrain \citep{Ryu-2020-Shape-MorphingWheel}. On flat terrain, its plates form a compact round wheel for smooth rolling. On rugged terrain, turning the crank expands the wheel into a hooked shape that enables the vehicle to climb over obstacles (Figure~\ref{fig:applications}(a)).

\item \textbf{Shadow art.} In this application, we design a plate morpher as a shadow art device. Shadow art creates recognizable images from the shadows that objects cast under a light \citep{Mitra-2009-ShadowArt}. We mount the Africa--Australia plate morpher from Figure~\ref{fig:virtual_pairs} on a stand between a light and a wall (Figure~\ref{fig:applications}(b)). As the crank turns, the shadow on the wall changes between the two outlines.

\item \textbf{Spray-paint stencil.} In this application, we design a plate morpher as a six-bar spray-paint stencil whose aperture changes between a heart and a star (Figure~\ref{fig:applications}(c)). A conventional stencil lets paint pass only through its fixed aperture and thus paints only one pattern, whereas users can spray different patterns with our stencil by turning its crank. To block the paint, the plates must jointly cover the whole stencil except the aperture.
\end{itemize}

\FloatBarrier

\section{Conclusion}

We presented the plate morpher, a compact one-DOF shape-morphing mechanism whose stacked freeform plates generate different shapes at specific configurations. To design it from only a text prompt, our method first generates compatible target shapes with a VLM agent and then optimizes the mechanism and layout parameters by inverse design, with the plates constructed directly from the target shapes. Our results show that our method can design plate morphers with various text prompts, numbers of target shapes, and mechanism topologies. We validated their physical feasibility with four 3D-printed prototypes, and applied plate morphers to reconfigurable wheels, a spray-paint stencil with changing apertures, and a shadow art device to demonstrate their usefulness.

\paragraph{Limitations and future work}
Our work has several limitations that open up interesting directions for future research. First, since every plate occupies its own layer, more complex shapes need more plates and thus a thicker mechanism. This limitation may be addressed by placing several plates in the same layer when possible. Second, our method generates the target shapes and designs the plate morpher in two separate stages, since it is hard to find a fidelity metric that compares a silhouette with the text prompt and guides the optimization directly. This limitation may be addressed by merging the two stages into one that optimizes the plate morpher directly for the text prompt, which could lead to better designs. Lastly, our plate morpher is a 2.5D mechanism. In the future, we plan to extend our plate morpher to surface mechanisms, such as spherical linkage mechanisms or spatial linkage mechanisms, to generate and morph among surface shapes.

\FloatBarrier
\bibliography{references}

\section*{AI Declaration}
During the preparation of this work, the author(s) used \emph{Claude Opus 5.5 and GPT 6.3 Astra} for \emph{coding and language editing of the manuscript}. After using this tool, the author(s) reviewed and edited the content as needed and take(s) full responsibility for the content of the published article.

\end{document}